\documentclass[11pt,a4paper]{article}
\usepackage[margin=25mm]{geometry}
\usepackage[T1]{fontenc}
\usepackage{lmodern,microtype,amsmath,amssymb,booktabs,graphicx,placeins}
\usepackage[hidelinks]{hyperref}
\title{Uncertainty and Decision Reliability in Meta-Analysis under Study Heterogeneity and Directional Bias}
\author{Arjun Mehta, Rahul Patel, Aryan Reddy\\ \small $^{1}$Indian Institute of Technology Delhi,
New Delhi, India}
\date{}
\begin{document}
\maketitle
\begin{abstract}
Evidence synthesis requires distinguishing a meaningful treatment effect from an imprecise estimate and from credible evidence of a practically negligible effect. Motivated by evaluations of language models on systematic-review conclusions, we study the statistical decision layer independently of text extraction. A hierarchical Gaussian simulator generates study-level estimates with varying precision, between-study heterogeneity and a directional bias assigned to a flagged subset. Six procedures are compared across 72 configurations, each with 6,000 simulated reviews: fixed-effect pooling, DerSimonian--Laird random effects, modified Hartung--Knapp intervals, quality-screened modified Hartung--Knapp intervals, an oracle reference, and majority sign voting. For 16 studies, heterogeneity SD 0.2 and a true null effect, nominal 95\% interval coverage decreases from 74.32\% to 60.38\% for fixed-effect pooling when bias is introduced. Modified Hartung--Knapp coverage decreases from 94.78\% to 80.92\%, whereas screened coverage remains 95.50\%. Screening also reduces decisive correct classifications for a true effect of 0.4 from 99.88\% under unscreened modified Hartung--Knapp to 81.27\% in the biased setting. These results quantify the trade-off between decisiveness, uncertainty and bias sensitivity under a transparent data-generating model. No language model, actual systematic review, or clinical intervention is evaluated.
\end{abstract}

\section{Introduction}
Scientific evidence synthesis integrates studies that may differ in precision, population, intervention implementation and study design. In medicine, the purpose of a systematic review is not merely to collect statements supporting a conclusion. It is to define a question, determine the relevant evidence and establish what the available studies justify. A reviewer may conclude that an intervention changes an outcome, that its effect is sufficiently small to be considered negligible for a particular purpose, or that existing evidence is too uncertain to justify either conclusion. These distinctions are crucial when the synthesis is intended to inform decisions rather than merely summarize text.

Large language models have motivated renewed interest in automating aspects of this process. The MedEvidence benchmark of Polzak and colleagues \cite{medevidence} pairs questions derived from systematic-review conclusions with their underlying sources. It evaluates several dimensions of evidence reasoning, including conflicting studies and uncertainty. Their work motivates examination of the statistical layer beneath the final textual answer. A model can extract study results correctly and still combine them in an inappropriate way. Conversely, a mathematically correct pooling rule cannot repair biased or irrelevant source information unless those problems are identified and addressed. Evaluating an end-to-end text system alone may make these failure modes difficult to disentangle.

Consider a set of estimates on a common continuous effect scale. Some estimates are more precise than others, and individual studies can have different true effects. An unweighted count of positive and negative estimates discards the information in their standard errors and effect magnitudes. Inverse-variance pooling uses precision but assumes that the weighting and variance model correspond to the target estimand. A random-effects model addresses genuine variability of effects across studies but does not automatically remove systematic bias. As more studies are added, intervals can become narrower around an inappropriate pooled quantity. Increasing decisiveness is therefore not necessarily evidence of improved reliability.

A related distinction concerns the meaning of uncertainty. A confidence interval that includes zero does not establish that the underlying effect is absent \cite{altman}. Conversely, when an effect is estimated precisely, it may be statistically distinguishable from zero without being sufficiently large to matter for a particular decision. To operationalize these differences in a controlled setting, we define a symmetric practical margin on the simulated effect scale. A conclusion of practical equivalence is allowed only if the entire reported interval lies within that margin. An effect-direction conclusion requires the interval to lie entirely beyond the margin on one side. Other intervals result in an uncertain classification. The chosen margin is a simulation parameter and is not a clinical threshold.

This separation between the support for a claim and the content of a claim also appears in medical AI beyond literature synthesis. Radiographic world modeling has been investigated for reasoning and report-conditioned evidence generation \cite{world}. In that setting, an output must be interpreted in relation to the evidence supporting it. The present study considers numerical evidence rather than images, and does not assess the world model. The analogy is methodological: fluent conclusions and visually compelling generated evidence each require independent checks of their evidential support.

We construct a factorial simulation in which the true mean effect, between-study heterogeneity, study count, precision and source bias can be controlled. All simulated study-level estimates are available directly to the evaluated rules, eliminating information retrieval and text extraction as confounders. A quality flag marks the subset potentially affected by bias; the flag is exact within the simulator, providing an idealized sensitivity analysis rather than an assessment of a real risk-of-bias tool. The comparison includes conventional pooled intervals and a majority sign baseline, with a known-parameter oracle as a numerical reference.

The objectives are to quantify interval coverage, evaluate correct and incorrect decisive classifications, and examine the cost of conservative inference under known bias. The design reports these quantities separately because a method that frequently abstains may have low unconditional error without resolving many questions. Likewise, a method that nearly always supplies a direction may be unreliable when evidence supports neither a meaningful positive nor negative effect. This article is a simulation study of statistical evidence synthesis, not a benchmark of language-model performance. Its purpose is to provide interpretable controls that could be integrated into future evaluations of evidence-reasoning systems.

\section{Related work}
\subsection{Systematic-review conclusions and AI evidence reasoning}
The MedEvidence study \cite{medevidence} uses source articles and expert-derived conclusions to examine the ability of language models to reason across medical evidence. Transparent review reporting is itself a separate objective, as formalized by PRISMA 2020 \cite{prisma}. This simulation is not a review of intervention evidence and does not claim compliance with a review-specific checklist. A key feature of such evaluation is that source concordance and the strength of evidence may vary between questions. A source that contains a positive estimate does not necessarily justify a positive conclusion when considered alongside other studies. The distinction can be examined in a synthetic numerical task without assessing the ability of a model to read clinical papers. Our design does not use MedEvidence questions or labels; it creates a separate numerical benchmark with a known data-generating process.

Medical evidence grounding provides another example of the importance of aligning a statement with its supporting observations. Xi and colleagues investigate grounding radiology-report findings into image segmentation \cite{ground}. In contrast, the present work concerns the relationship between aggregated numerical estimates and a final conclusion about an effect. These are different forms of evidence alignment, and neither of the cited imaging studies is a baseline for our statistical methods. Their relevance is to the broader problem of evaluating whether generated or synthesized information remains supported by its inputs.

\subsection{Fixed-effect and random-effects synthesis}
Inverse-variance estimation provides a natural reference when independent studies estimate a common parameter with known sampling variances. When study effects vary, a random-effects formulation adds a between-study variance component. DerSimonian and Laird proposed a moment-based estimator that facilitates this form of meta-analysis \cite{dl}. The estimated heterogeneity enters study weights and the standard error of the combined estimate. Small samples of studies can make heterogeneity estimates uncertain. Treating the estimate of heterogeneity as known can consequently lead to coverage below the nominal level.

Hartung--Knapp adjustments address part of this uncertainty by using a residual scale factor and a reference $t$ distribution. R\"over and colleagues analyze the behavior of this approach and a modified version when few studies are available \cite{roever}. The modification floors the residual scale at one, preventing the adjusted standard error from becoming smaller than the unadjusted random-effects standard error. The trade-off is that intervals may be wider in certain settings. Guidance on evidence synthesis with very few studies also emphasizes that the interpretation of a pooled estimate depends on assumptions about the relationship between studies \cite{few}. We compare selected interval constructions under a single common simulated estimand rather than claiming a comprehensive comparison of available meta-analytic methods.

\subsection{Study bias and evidence certainty}
The presence of between-study heterogeneity is distinct from the presence of bias. A model can allow true study effects to vary while still assuming that each estimator is centered at the relevant study effect. Violations of this assumption can affect the pooled estimate. Cochrane guidance discusses limitations of random-effects pooling in the presence of systematic differences between larger and smaller studies \cite{cochrane}. In our simulation, a known subset of studies has lower precision and a common directional bias, which provides a deliberately simple mechanism for investigating this issue.

Small-study effects can also be investigated through asymmetry diagnostics, as in the work of Egger and colleagues \cite{egger}; such diagnostics do not identify a known biased subset with certainty. The present flag is supplied by construction, not inferred from a funnel plot. Risk-of-bias assessment is more complex in empirical research. RoB 2 evaluates potential sources of bias in a result from a randomized trial \cite{rob}. GRADE distinguishes the assessment of evidence certainty from the strength of a recommendation \cite{grade}. Our binary flag does not implement RoB 2 and does not model disagreement between assessors. Its role is to make a subset available for a controlled sensitivity analysis. A flagged study is not necessarily biased in reality, and a study with no flag is not guaranteed to be unbiased. A future assessment would need to consider errors in quality judgment, outcome selection and differences in population. The present comparison assumes away these issues to focus on the statistical consequences of imperfect evidence.

\subsection{Equivalence and uncertainty-aware decisions}
The difference between absence of statistical evidence and evidence of a negligible effect is a longstanding concern \cite{altman}. Equivalence testing introduces a prespecified margin to define what constitutes a small enough effect \cite{lakens}. Here we use a conservative interval-containment rule to classify simulated pooled estimates. It requires a full two-sided 95\% interval to lie inside the equivalence region; it is not the usual 90\% interval formulation of two one-sided tests at significance level 0.05. This choice makes the decision policy explicit and comparable across interval methods.

An uncertainty-aware classifier may choose not to supply a decisive conclusion. The proportion of decisive outputs must be reported alongside the proportion of errors among them. Otherwise a method can appear safe simply because it rarely commits, or appear helpful simply because it supplies many answers. The distinction is particularly important for a system intended to summarize evidence for a human reviewer. The current study evaluates both unconditional incorrect conclusions and conditional error given a decisive response. Neither is a measure of clinical benefit, since the costs of false decisions and abstention depend on the actual application.

\section{Methods}
\subsection{Data-generating model}
Let $k$ denote the number of simulated studies in a review. Study-level estimate $y_i$ has the representation
\begin{equation} y_i=\mu+b_i+u_i+e_i,\quad u_i\sim\mathcal N(0,\tau^2),\quad e_i\sim\mathcal N(0,s_i^2).\label{eq:model}\end{equation}
The common target is the unbiased population mean $\mu$. The independent $u_i$ represent between-study variation, while independent $e_i$ represent sampling variation conditional on the study standard error $s_i$. The first half of the studies have $s_i\sim U(0.10,0.20)$ and $b_i=0$. The remaining half have $s_i\sim U(0.20,0.40)$ and $b_i=b$. All standard errors are treated as known, and independently sampled across studies. The second half has an observed quality flag regardless of whether the bias is zero or positive. The design varies $b\in\{0,0.3\}$, $\tau\in\{0,0.2,0.5\}$, $k\in\{6,16,40\}$ and $\mu\in\{-0.4,0,0.15,0.4\}$. The effect scale is arbitrary and dimensionless. No values are extracted from a clinical trial or used as an estimate of an actual treatment effect.

\subsection{Pooling estimators and interval constructions}
For fixed-effect pooling, let $w_i=s_i^{-2}$. The pooled estimate is $m_F=\sum_iw_iy_i/\sum_iw_i$, with nominal variance $1/\sum_iw_i$. The interval uses the standard normal 0.975 quantile. The DerSimonian--Laird variance estimate is
\begin{align} Q_F&=\sum_iw_i(y_i-m_F)^2,\\ c&=\sum_iw_i-\frac{\sum_i w_i^2}{\sum_iw_i},\\ \widehat\tau^2&=\max(0,(Q_F-k+1)/c).\end{align}
With $w_i^*=(s_i^2+\widehat\tau^2)^{-1}$, the random-effects estimate is $m_R=\sum_iw_i^*y_i/\sum_iw_i^*$. The DL-normal interval uses variance $v_R=1/\sum_iw_i^*$ and the normal critical value. The modified Hartung--Knapp interval retains the same center, but uses
\begin{equation} q_R=\frac{\sum_iw_i^*(y_i-m_R)^2}{k-1},\quad m_R\pm t_{k-1,0.975}\sqrt{v_R\max(1,q_R)}.\end{equation}
For the screened version, the same modified procedure is applied only to the unflagged half of the studies, recomputing all quantities and degrees of freedom on that subset. The oracle subtracts the known simulated $b_i$ from each estimate and uses the known $\tau$ in the inverse-variance weights; it is not an implementable empirical method when bias and heterogeneity are unknown. Finally, majority sign voting returns positive or negative according to which sign appears more often, with ties returning uncertain. Sign voting has no interval or equivalence output.

\begin{table}[htbp]\centering\caption{Comparison procedures. The oracle has access to simulator parameters.}\begin{tabular}{lll}\toprule Method & Study subset & Interval \\\midrule Fixed & All & Normal, fixed effect\\ DL-normal & All & Normal, DL weights\\ Modified HK & All & Modified $t$ interval\\ Screened HK & Unflagged & Modified $t$ interval\\ Oracle & All, bias corrected & Normal, known variance\\ Sign vote & All & None\\\bottomrule\end{tabular}\end{table}

\subsection{Decision policy and evaluation}
For a pooled interval $[L,U]$, set the practical margin $\delta=0.1$. The output is positive if $L>\delta$, negative if $U<-\delta$, equivalent if $L\geq-\delta$ and $U\leq\delta$, and uncertain otherwise. The simulator defines the underlying target class by whether $\mu$ lies above, below or inside the practical margin. An uncertain response is treated as abstention, not as a ground-truth category. This is intentionally different from the five-class labeling of MedEvidence, which includes insufficient data and uncertainty defined by review authors. The numerical benchmark does not reproduce those labels.

Each configuration uses six random seeds (920--925) with 1,000 independently generated reviews per seed. All procedures are evaluated on paired realizations within a configuration. The same seed values are reused across configurations for reproducibility; cross-cell estimates are not treated as independent. The total is 432,000 simulated review-by-configuration realizations. The primary statistical metrics are coverage of the population mean, mean interval width, bias and root mean squared error. The primary decision metrics are correct decisive fraction, wrong decisive fraction and uncertain fraction. The three sum to one; the conditional wrong fraction is the wrong fraction divided by the decisive fraction and is undefined if no conclusion is decisive. This fraction is computed from pooled counts across equal-sized seed batches. No significance tests comparing methods are performed.

\subsection{Analytical controls}
For arbitrary fixed weights $a_i$ summing to one, Eq.~\ref{eq:model} implies conditional mean error $\sum_i a_ib_i$ and variance $\sum_i a_i^2(s_i^2+\tau^2)$ given the standard errors. The fixed-effect interval ignores the $\tau^2$ contribution. In the absence of bias, this can cause undercoverage even when the estimate remains unbiased. In the presence of bias, the distribution of the error is shifted, so increasing the estimated standard error alone need not restore nominal coverage. Random-effects weights also depend on observed estimates through $\widehat\tau$, so the fixed-weight expression should not be applied to them as an exact unconditional identity. The oracle has exact normal coverage conditional on the generated standard errors because both bias and variance are known. This establishes an internal reference for the simulation.

\section{Results}
\subsection{Coverage under heterogeneity and directional bias}
\begin{table}[htbp]\centering\small\caption{Coverage (\%) and mean interval width at the null, $k=16$, $\tau=0.2$.}\label{tab:cov}
\begin{tabular}{lrrrr}\toprule
Method & Cov., $b=0$ & Cov., $b=.3$ & Width, $b=0$ & Width, $b=.3$ \\ \midrule
Fixed & 74.32 & 60.38 & 0.176 & 0.176 \\
DL-normal & 92.23 & 73.07 & 0.276 & 0.305 \\
Modified HK & 94.78 & 80.92 & 0.307 & 0.345 \\
Screened HK & 95.50 & 95.50 & 0.412 & 0.412 \\
Oracle & 95.05 & 95.05 & 0.282 & 0.282 \\
\bottomrule
\end{tabular}\end{table}
\begin{table}[htbp]\centering\small\caption{Decision partition (\%) under strong negative and positive means, $k=16$, $\tau=0.2$, $b=0.3$.}\label{tab:dec}
\begin{tabular}{lrrr}\toprule
Mean: method & Correct & Wrong & Uncertain \\ \midrule
-0.4: Fixed & 97.28 & 0.00 & 2.72 \\
-0.4: DL-normal & 69.70 & 0.00 & 30.30 \\
-0.4: Modified HK & 60.38 & 0.00 & 39.62 \\
-0.4: Screened HK & 81.65 & 0.00 & 18.35 \\
-0.4: Oracle & 98.58 & 0.00 & 1.42 \\
-0.4: Sign vote & 99.33 & 0.17 & 0.50 \\
0.4: Fixed & 99.95 & 0.00 & 0.05 \\
0.4: DL-normal & 99.97 & 0.00 & 0.03 \\
0.4: Modified HK & 99.88 & 0.00 & 0.12 \\
0.4: Screened HK & 81.27 & 0.00 & 18.73 \\
0.4: Oracle & 98.38 & 0.00 & 1.62 \\
0.4: Sign vote & 100.00 & 0.00 & 0.00 \\
\bottomrule
\end{tabular}\end{table}
\begin{table}[htbp]\centering\small\caption{Null coverage (\%), mean estimation error and interval width by study count at $\tau=0.2$, $b=0.3$.}\label{tab:count}
\begin{tabular}{lrrr}\toprule
Count: method & Coverage & Error & Width \\ \midrule
6: Fixed & 68.72 & 0.062 & 0.290 \\
6: DL-normal & 84.62 & 0.108 & 0.492 \\
6: Modified HK & 94.13 & 0.108 & 0.676 \\
6: Screened HK & 99.47 & 0.001 & 1.191 \\
6: Oracle & 94.55 & 0.001 & 0.461 \\
16: Fixed & 60.38 & 0.060 & 0.176 \\
16: DL-normal & 73.07 & 0.105 & 0.305 \\
16: Modified HK & 80.92 & 0.105 & 0.345 \\
16: Screened HK & 95.50 & 0.000 & 0.412 \\
16: Oracle & 95.05 & -0.001 & 0.282 \\
40: Fixed & 45.93 & 0.059 & 0.111 \\
40: DL-normal & 42.10 & 0.106 & 0.194 \\
40: Modified HK & 48.50 & 0.106 & 0.207 \\
40: Screened HK & 95.42 & -0.001 & 0.233 \\
40: Oracle & 95.37 & -0.001 & 0.178 \\
\bottomrule
\end{tabular}\end{table}

\begin{figure}[htbp]\centering\includegraphics[width=\linewidth]{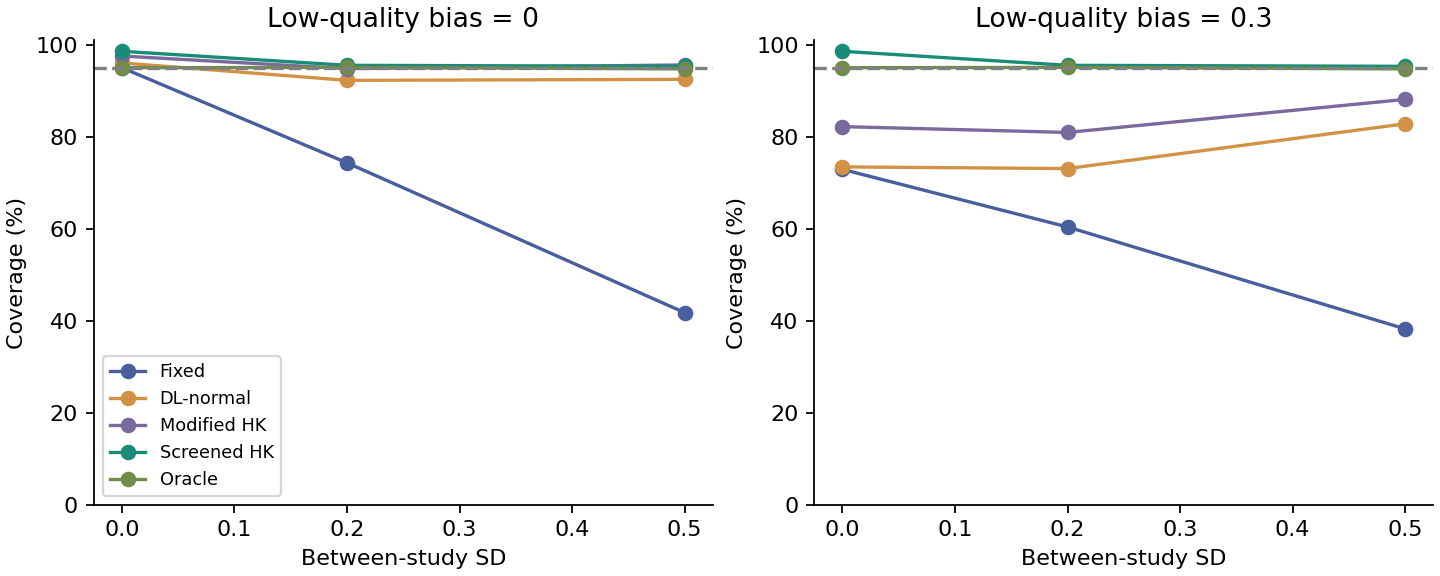}\caption{Coverage of nominal 95\% intervals under heterogeneous effects, with and without systematic bias in flagged studies. The setting contains 16 studies and a true mean of zero.}\label{fig:cov}\end{figure}

Table~\ref{tab:cov} reports the setting with 16 studies, $\tau=0.2$ and a true mean of zero. Without bias, fixed-effect coverage is well below 95\%; the modified HK interval is much closer to nominal. Introducing directional bias reduces coverage for all three unscreened estimated interval methods. The screened method is unchanged because the bias is restricted to excluded studies and the random draws for the retained studies are identical across the two bias settings. The oracle likewise is unchanged after exact bias correction. Figure~\ref{fig:cov} shows coverage as heterogeneity varies. These results are conditional on the specified simulator and should not be interpreted as empirical estimates of coverage in published medical reviews.

\subsection{Decisiveness, error and abstention}
\begin{figure}[htbp]\centering\includegraphics[width=\linewidth]{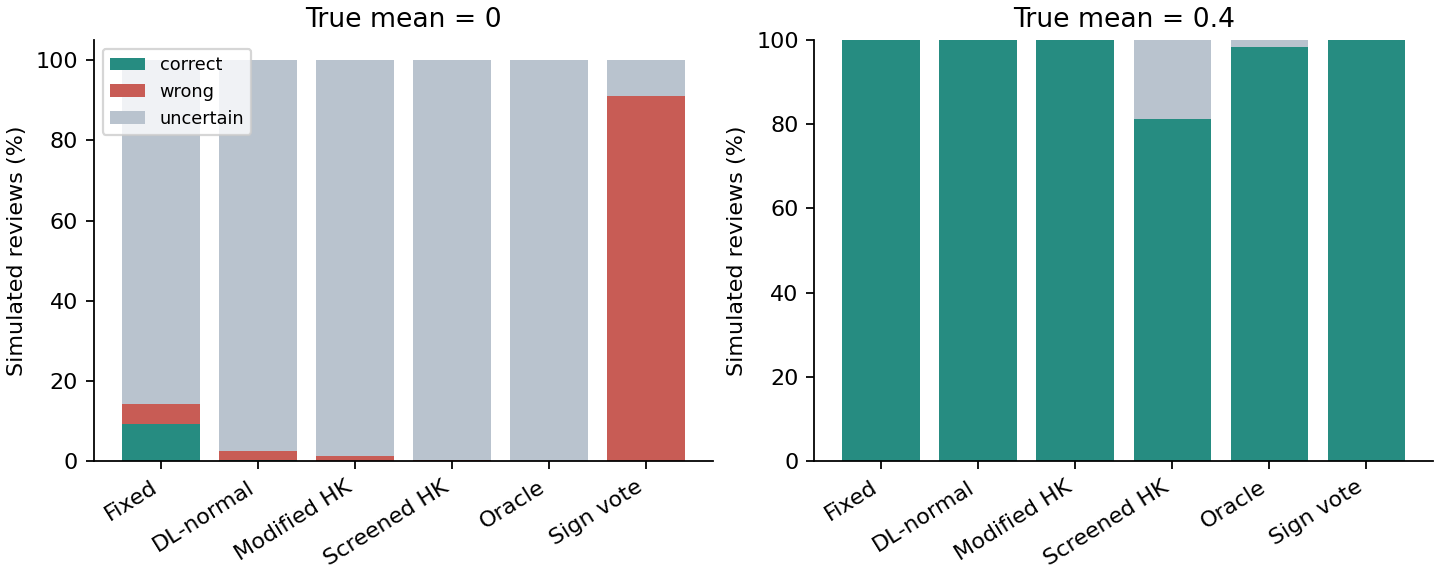}\caption{Correct, wrong and uncertain fractions at $k=16$, $\tau=0.2$, $b=0.3$. The sign-vote baseline has no equivalence category.}\label{fig:dec}\end{figure}

A sign majority almost always produces a direction when there is a clear nonzero mean. At the null, it cannot produce the equivalence category and is therefore structurally prone to wrong decisive classifications. Its error in the null setting is 90.97\% when bias is present, with the remainder tied. Interval rules are more selective. For the same setting, modified HK yields 1.27\% wrong decisive outcomes and 98.63\% abstentions; screening reduces unconditional wrong decisions further but also yields very few decisive outcomes. Low unconditional error is thus not by itself an indication of an informative method. Figure~\ref{fig:dec} shows the partition for a null and a strong positive mean. Table~\ref{tab:dec} shows the corresponding classifications for a strong negative and a strong positive mean as well.

\begin{figure}[htbp]\centering\includegraphics[width=.85\linewidth]{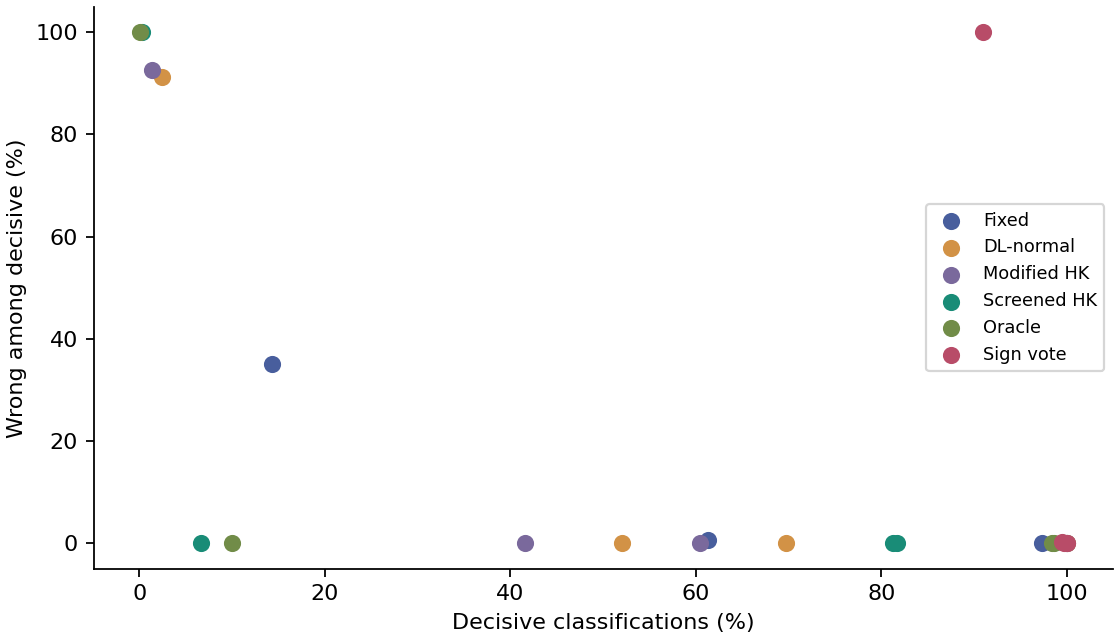}\caption{Decision fraction and conditional error across the four true means at $k=16$, $\tau=0.2$, $b=0.3$. Each point represents an effect setting, not a tuned threshold.}\label{fig:select}\end{figure}

Under the strong positive mean, the common bias acts in the same direction as the true effect. Unscreened estimators can be highly decisive even while their intervals undercover the actual mean. The screened method is less decisive but avoids that particular bias mechanism. In the negative-mean setting the same positive bias works against the effect direction; the asymmetry illustrates why results must be stratified by both true direction and source bias. The study's conditional error plot (Fig.~\ref{fig:select}) describes the fraction of wrong outputs among decisive outputs, not the probability that any specific conclusion is correct. When decisiveness is rare the conditional fraction can be numerically unstable, and should be interpreted together with the denominator.

\subsection{Precision and study count}
\begin{figure}[htbp]\centering\includegraphics[width=.85\linewidth]{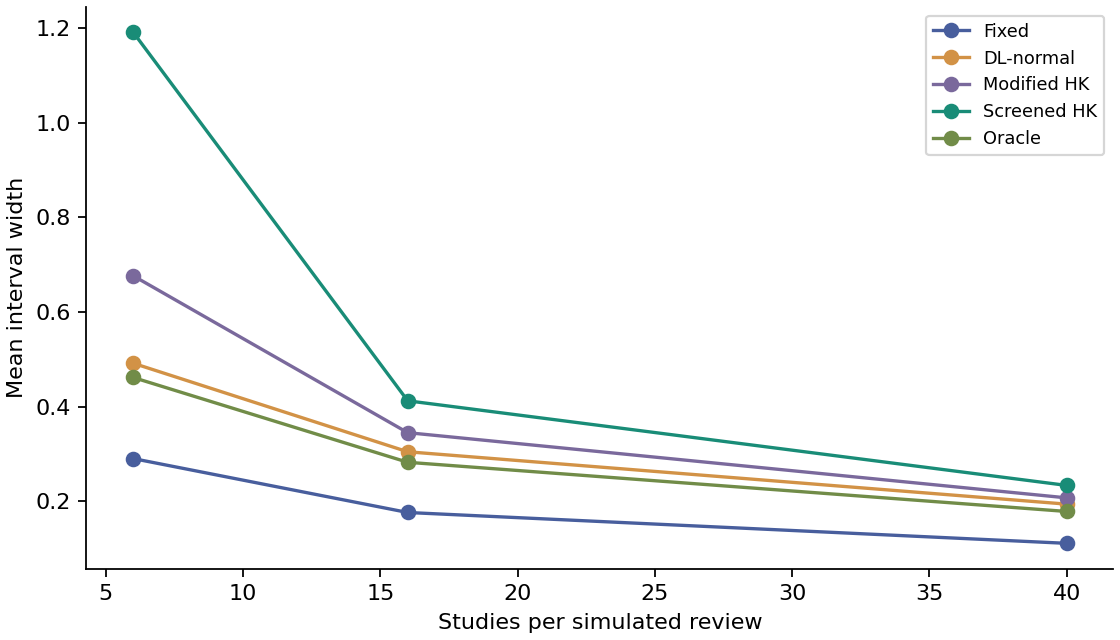}\caption{Mean interval width as a function of study count at $\mu=0$, $\tau=0.2$, $b=0.3$.}\label{fig:width}\end{figure}

Table~\ref{tab:count} reports the associated coverage and bias by study count. Figure~\ref{fig:width} compares interval width over study counts in the biased null setting at moderate heterogeneity. Screening retains half the studies and can yield wider intervals. The cost of excluding sources is therefore observable even in a model where the quality flags are exact. At higher study counts, interval widths generally shrink; this does not necessarily remove directional bias from a pooled estimate. The simulation retains the separate coverage metric to detect this failure. Across the full factorial grid the oracle coverage differs from 0.95 by at most 0.0045, consistent with Monte Carlo variation. The saved output checks verify the classification partitions and the finite nonnegative interval widths.

\subsection{Interpretation of false decisions at the practical margin}
The coverage and decision metrics have a useful formal relationship. If the interval contains the true mean, a decisive classification cannot be incorrect under the chosen decision rule, except at boundary conventions of probability zero for the simulated estimates. For example, if $\mu$ is inside the practical region and $L>\delta$, then $\mu<L$ and the interval misses the target. If $\mu>\delta$ but the interval lies completely inside the practical region, it must also miss the target. Thus wrong decisive conclusions are a subset of the noncoverage events. The unconditional error is bounded by the noncoverage probability. The bound does not imply that the conditional error among decisive conclusions is small, since the latter divides by the decision probability.

The same reasoning illustrates why a high coverage method can yield few correct equivalence outputs. If the interval half-width exceeds $\delta$, the entire interval cannot fit within $[-\delta,\delta]$ for any center. A method may have the correct center and nominal uncertainty yet be incapable of a decisive equivalence conclusion at a particular sample size. This is a limitation of available precision, not necessarily a statistical algorithm failure. Under the oracle, conditional on the standard errors, the half-width is deterministic and its center is normal with mean $\mu$. Therefore the probability of equivalence is zero when $h>\delta$, and otherwise equals
\begin{equation}
 \Phi\left(\frac{\delta-h-\mu}{\sqrt{v}}\right)-\Phi\left(\frac{-\delta+h-\mu}{\sqrt{v}}\right),
\end{equation}
where $h=z\sqrt v$. The formula clarifies why a distinction between a null effect and uncertainty cannot be reduced to a single sign test. It also emphasizes that the margin and precision determine what can be resolved even with perfect knowledge of the statistical model. These analytical observations concern the stipulated decision policy only; they do not supply a clinical equivalence threshold.

\section{Discussion}
\subsection{Bias cannot be reduced to heterogeneity}
The numerical results support a distinction between uncertainty from genuinely varying effects and systematic deviation of estimators from the target. A variance component addresses the former under the random-effects model. It does not, by construction, correct the mean of a biased estimator. In the simulation, the biased subset is also less precise. Fixed-effect weighting downweights it, but does not eliminate it. Random-effects weighting can increase its relative influence as the heterogeneity component dominates the within-study variance. Modified HK intervals account for an additional source of uncertainty, yet their centers remain affected by the original weighting. This explains why better coverage under unbiased conditions does not imply protection against directional bias.

Screening is an idealized alternative that trades the available information for a subset whose data-generating mechanism is unbiased. The simulation assumes that the retained studies represent the same mean effect as the full population. In actual research, an exclusion criterion could alter the target population or exclude informative studies. A sensitivity analysis should therefore be interpreted alongside the design and risk-of-bias judgments that motivated it. Our results do not establish that excluding flagged studies is universally preferable. They show the behavior of one transparent exclusion rule when the flag and bias mechanism are specified exactly.

\subsection{Implications for AI-assisted evidence synthesis}
An AI-assisted workflow could benefit from separating extraction, eligibility assessment, statistical synthesis and the expression of uncertainty. For numerical outcomes compatible with a pooled estimand, an explicit statistical calculation can serve as an auditable reference. The language component would need to preserve the study standard errors and the meaning of effect direction, and distinguish evidence of equivalence from a failure to detect a difference. Where pooling is not appropriate, the workflow should not manufacture a pooled number simply to obtain a decisive answer. The present simulator does not evaluate such a workflow or demonstrate an improvement in language-model accuracy. It establishes a small set of reproducible stress conditions that can be used to design later assessments.

The sign baseline highlights a specific information loss: neither precision nor magnitude enters a majority vote. In real reviews a textual conclusion also depends on clinical relevance, consistency of outcome definitions and certainty of evidence. Our simulation removes these challenges, so the results should not be interpreted as a complete theory of review judgments. It provides a test of the statistical layer under known inputs, distinct from the source selection and domain reasoning studied in MedEvidence. Future work would require expert annotations, careful provenance of extracted effect sizes, and evaluation of actual model outputs against appropriate reference analyses.

\section{Limitations}
All studies and outcomes are synthetic. Study-level estimates are normal with known standard errors; binary and time-to-event outcomes, dependent estimates, selective reporting, missing outcomes and outcome-scale harmonization are not modeled. Bias is a constant additive shift in exactly half the studies, and the quality flag is perfect by design. We do not implement the full GRADE framework or a validated risk-of-bias assessment. The equivalence margin is illustrative, not medically justified. The decision policy is intentionally conservative and not equivalent to a complete systematic review. No actual literature retrieval, language-model prompting, or clinician assessment was performed. The oracle uses parameters inaccessible in a real review. Therefore the observed performance cannot be generalized directly to real medical conclusions or to particular language models.

\section{Conclusion}
Evidence synthesis can be confidently wrong when uncertainty or bias is mishandled. In a factorial Gaussian simulation, the performance of standard pooling rules depends on heterogeneity and the presence of directional bias. Modified Hartung--Knapp intervals improve coverage relative to conventional fixed-effect intervals in the illustrated heterogeneous settings, while screening an exactly identified biased subset can improve coverage at the cost of decisiveness. The explicit distinction between meaningful effects, practical equivalence and uncertain conclusions provides a reproducible statistical reference for future evidence-reasoning research. Clinical evaluation and validation of actual AI systems remain separate tasks.

\FloatBarrier
\section*{Declarations}
\textbf{Ethics and consent.} This is a computational simulation without human participants, patient records or animal experiments.

\textbf{Data and code availability.} The accompanying reproducibility archive contains executable Python code, seed-level metrics, aggregate results, figures, and numerical verification output. No external clinical data were used.

\end{document}